\documentclass[twocolumn,prl,superscriptaddress,showpacs,floatfix]{revtex4-1}
\usepackage[latin9]{inputenc}
\usepackage{amsmath}
\usepackage{amssymb}
\usepackage{graphicx}

\makeatletter
\usepackage{bm}\usepackage{xcolor}

\newcommand{\bk}{\mathbf{k}}
\newcommand{\bq}{\mathbf{q}}

\newcommand{\eB}{\varepsilon_B}
\newcommand{\eF}{\varepsilon_F}

\makeatother

\begin{document}
\title{Altermagnetic Fermi superfluids at the BEC-BCS crossover}
\author{Xia-Ji Liu}
\affiliation{Centre for Quantum Technology Theory, Swinburne University of Technology,
Melbourne 3122, Australia}
\author{Hui Hu}
\affiliation{Centre for Quantum Technology Theory, Swinburne University of Technology,
Melbourne 3122, Australia}
\date{\today}
\begin{abstract}
We investigate the zero-temperature phase diagram of a two-dimensional
$s$-wave Fermi superfluid with $d$-wave altermagnetic spin splitting
across the BEC-BCS crossover, using Gaussian pair-fluctuation theory
beyond mean-field. We predict a remarkably broad stability window
for the inhomogeneous Fulde-Ferrell-Larkin-Ovchinnikov (FFLO) superfluid,
which emerges beyond a critical altermagnetic coupling $\lambda_{c}$
and extends from the BCS regime into the crossover region. The instability
of the uniform superfluid is driven by two distinct mechanisms: quasiparticle
gap closing on the BCS side and softening of a finite-momentum roton
minimum in the Goldstone-mode dispersion near the crossover. Both
are unified by the Landau criterion, according to which the critical
superfluid velocity vanishes at $\lambda_{c}$ through either fermionic
or collective excitations. At weak attraction, the FFLO phase terminates
at a second critical coupling $\lambda_{\mathrm{FFLO}}$, beyond which
the system becomes normal. Remarkably, for sufficiently strong altermagnetic
coupling, a re-entrant FFLO phase emerges, enclosing a pocket of normal
state on the BCS side. We further show that altermagnetism substantially
reshapes the equation of state, with modest effects in the BCS regime
but pronounced changes near unitarity and on the BEC side, where the
effective mass of composite bosons is enhanced.
\end{abstract}
\maketitle
Altermagnets are collinear magnetic materials with vanishing net magnetization,
in which crystal symmetries relating the magnetic sublattices give
rise to momentum-dependent spin splitting with $d$-, $g$- or $i$-wave
symmetry \citep{Hayami2019,Smejkal2022a,Smejkal2022b,Jungwirth2025}.
This nonrelativistic spin splitting has been experimentally observed
by photoemission in MnTe \citep{Krempasky2024} and subsequently imaged
and manipulated on the nanoscale \citep{Amin2024}. Although altermagnetism
in RuO$_{2}$, one of the most extensively studied candidate materials,
is still debated \citep{Hiraishi2024}, superconductivity has been
reported in strained RuO$_{2}$ films \citep{Uchida2020}. The interplay
between altermagnetism and superconductivity has since emerged as
an active research frontier \citep{Mazin2025,Fukaya2025,LiuHuLiu2026RPP}.
The spin splitting is even in momentum, but breaks time-reversal symmetry,
and acts on spin-singlet Cooper pairs as an effective momentum-dependent
Zeeman field, which averages to zero over the Fermi surface. This
distinctive structure has been predicted to give rise to a range of
unconventional superconducting phenomena, including anomalous Josephson
effects \citep{Ouassou2023}, finite-momentum pairing without magnetic
field \citep{Zhang2024,Chakraborty2024,Sumita2025,Sim2025,Hong2025,HuLiuLiu2025,LiuHuLiu2026PRB,LiuHu2026AAPPS,Tolbatov2026},
Bogoliubov Fermi surfaces \citep{Hong2025,Zhao2026} and topological
superconductivity \citep{Zhu2023}. Microscopic pairing mechanisms
in altermagnets have also been proposed \citep{Brekke2023}.

\begin{figure}[b]
\centering{}\includegraphics[width=0.5\textwidth]{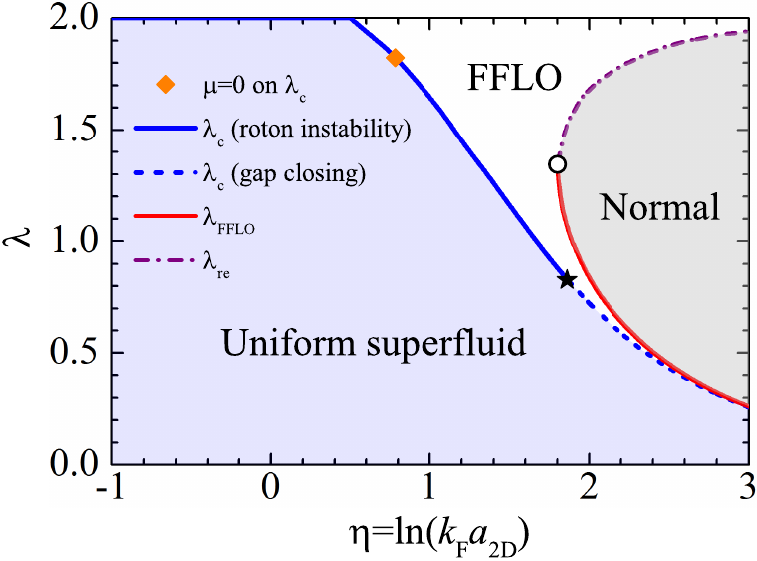}
\caption{Zero-temperature phase diagram, as a function of the interaction parameter
$\eta=\ln(k_{F}a_{2D})$ and the altermagnetic coupling $\lambda$.
The critical coupling $\lambda_{c}$ from the uniform superfluid to
the FFLO phase is set by a finite-momentum roton instability (blue
solid) or by the quasiparticle gap closing (blue dashed). The star
marks the switch between the two mechanisms, $(\eta,\lambda)=(1.865,0.827)$.
On the BCS side, a normal-state pocket (grey) was enclosed by the
FFLO-normal boundary $\lambda_{{\rm FFLO}}$ (red solid) and the re-entrant
line $\lambda_{{\rm re}}$ (purple dot-dashed), with a tip marked
by the open circle, $(1.804,1.347)$.}
\label{fig1}
\end{figure}

Among these proposed routes, field-free finite-momentum pairing and
the associated exotic Fulde-Ferrell-Larkin-Ovchinnikov (FFLO) state
\citep{FF1964,LO1965} have attracted enduring interest, since its
experimental realization has remained elusive for over six decades
\citep{Casalbuoni2004}. A key limitation of recent proposals for
altermagnetic FFLO superfluidity, however, is their focus on the weak-coupling
BCS regime \citep{Zhang2024,Chakraborty2024,Hong2025,HuLiuLiu2025},
where mean-field theories typically predict a relatively narrow stability
window that hinders experimental detection. Exploring the strong-coupling
regime across the BEC-BCS crossover, from a Bose-Einstein condensate
(BEC) of tightly bound pairs to a Bardeen-Cooper-Schrieffer (BCS)
superfluid, may therefore provide a promising avenue toward realizing
this elusive state. This regime is experimentally accessible: altermagnetic
spin splitting in crystalline materials can be comparable to the Fermi
energy, while altermagnetic order can potentially be engineered in
ultracold Fermi-Hubbard systems \citep{Das2024}, with interactions
independently tunable across a Feshbach resonance. In particular,
two-dimensional (2D) Fermi gases are routinely realized across the
BEC-BCS crossover \citep{Makhalov2014,Ries2015,Murthy2015,Fenech2016,Boettcher2016},
offering a versatile platform to investigate the interplay of strong
pairing correlations and altermagnetism and potentially realize FFLO
superfluidity beyond the weak-coupling paradigm.

Mean-field theory, however, fails to capture the interaction-dependent
equation of state in 2D, where it predicts an interaction-independent
result \citep{Randeria1989}, motivating a beyond-mean-field treatment
of the BEC-BCS crossover. Here, we employ Gaussian pair-fluctuation
(GPF) theory \citep{He2015}, which incorporates quantum fluctuations
of the pairing field and quantitatively captures the equation of state
across the crossover, in agreement with quantum Monte Carlo calculations
and experiments \citep{He2015,Hu2006,Diener2008,Bertaina2011,Shi2015},
while recovering the physics of weakly interacting composite bosons
in the BEC limit \citep{He2015,Salasnich2015,Petrov2001}.

We uncover a remarkably broad FFLO stability region and a qualitatively
new zero-temperature phase diagram (Fig. \ref{fig1}). At and slightly
below unitarity, the uniform superfluid survives up to the maximum
altermagnetic coupling, $\lambda\to2$, whereas toward the BCS regime
it gives way to FFLO pairing through two distinct mechanisms, separated
by a switch at $\eta_{\mathrm{sw}}\simeq1.865$. Deep in the BCS regime,
the instability occurs through quasiparticle gap closing, while closer
to the crossover it is driven by softening of a finite-momentum roton
in the collective phase-mode dispersion, despite a fully gapped fermionic
spectrum. Both mechanisms are unified by the Landau criterion, with
the critical superfluid velocity vanishing at the instability. Remarkably,
the FFLO phase also exhibits re-entrant behavior on the BCS side,
enclosing a pocket of normal state bounded by the FFLO transition
and a re-entrant pairing boundary near $\lambda=2$. These findings
reveal how quantum fluctuations fundamentally reshape altermagnetic
superfluidity and open a promising route to realizing FFLO pairing
over an extended parameter regime.

\textit{Model Hamiltonian}. We start by considering spin-1/2 fermions
of mass $m$ in 2D, subject to $d_{xy}$-wave altermagnetic spin splitting
and an attractive $s$-wave contact interaction of strength $g<0$
\citep{HuLiuLiu2025}. The single-particle dispersions are $\xi_{\bk\sigma}=\varepsilon_{\bk}-\mu+\sigma J_{\bk}$,
with $\varepsilon_{\bk}=\hbar^{2}k^{2}/(2m)$, $J_{\bk}=\lambda\hbar^{2}k_{x}k_{y}/(2m)$,
and $\sigma=\pm1$ for $\uparrow,\downarrow$. A rotation of our model
by $45^{\circ}$ in momentum space recovers the $d_{x^{2}-y^{2}}$
form of altermagnetism considered in Ref. \citep{Tolbatov2026}. By
writing $\xi_{\bk\sigma}+\mu=(\hbar^{2}/2m)\,\bk^{T}A_{\sigma}\bk$,
we introduce the 2 by 2 matrix,
\begin{equation}
A_{\sigma}=\begin{pmatrix}1 & \sigma\lambda/2\\
\sigma\lambda/2 & 1
\end{pmatrix},\quad\det A_{\sigma}=1-\frac{\lambda^{2}}{4}\equiv s^{2},\label{eq:A}
\end{equation}
which makes explicit that each spin band describes an anisotropic
parabola. The band structure is bounded from below only for $\lambda<2$,
and the density of states per spin, $m/(2\pi\hbar^{2}s)$, diverges
as $\lambda\to2$. In 2D, the contact interaction $g$ is regularized
in terms of the two-body binding energy, $1/g=-V^{-1}\sum_{\bk}(2\varepsilon_{\bk}+\eB)^{-1}$,
and the interaction strength is characterized by $\eta=\ln(k_{F}a_{2D})$,
with $\eB/\eF=8e^{-2(\eta+\gamma)}$ and the Fermi wave-vector $k_{F}=\sqrt{2\pi n}$
\citep{Randeria1989,He2015}. Accordingly, the BEC, strongly interacting,
and BCS regimes correspond to $\eta\lesssim-1$, $|\eta|\lesssim1$
(with unitarity at $\eta=0$) and $\eta\gtrsim1$.

\emph{Mean field theory.} For a uniform pairing gap $\Delta$, the
quasiparticle energies are given by $E_{\bk}^{\pm}=E_{\bk}\pm J_{\bk}$
\citep{HuLiuLiu2025}, where $E_{\bk}=\sqrt{(\varepsilon_{\bk}-\mu)^{2}+\Delta^{2}}$.
The altermagnetic contribution is proportional to the identity in
Nambu space, shifting the quasiparticle branches without modifying
the BCS eigenvectors \citep{HuLiuLiu2025}. Consequently, as long
as both branches remain positive, the mean-field ground-state energy
and equation of state are independent of $\lambda$, namely $\mu=\eF-\eB/2$
and $\Delta=\sqrt{2\eB\eF}$ \citep{Randeria1989}. Since $|J_{\bk}|\le\lambda\varepsilon_{\bk}/2$,
with equality attained along the diagonals, the minimum quasiparticle
excitation energy is \citep{HuLiuLiu2025}
\begin{equation}
E_{g}=\min_{\bk}\big(E_{\bk}-|J_{\bk}|\big)=s\Delta-\frac{\lambda\mu}{2},\label{eq:Eg}
\end{equation}
provided that $\mu+\lambda\Delta/(2s)\ge0$. For $\mu>0$ the quasiparticle
gap closes at $\lambda_{g}=2\Delta/\sqrt{\mu^{2}+\Delta^{2}}$ \citep{HuLiuLiu2025,Tolbatov2026},
giving rise to Bogoliubov Fermi pockets along the diagonals. In contrast,
for $\mu<0$ the quasiparticle spectrum remains fully gapped for all
$\lambda<2$. We have calculated the mean-field thermodynamic potential
$\Omega_{{\rm MF}}$ and determined the qualitative mean-field phase
diagram at the BEC-BCS crossover, which is presented in the Supplemental
Material (SM) \citep{SM}.

\emph{Gaussian pair fluctuations.} To incorporate quantum fluctuations
beyond mean-field, particularly in the crossover regime, we follow
Refs. \citep{He2015,Hu2006,Diener2008} and expand the action to quadratic
order in the pairing-field fluctuations $\varphi$ around the mean-field
saddle point. At zero temperature, the thermodynamic potential takes
the form $\Omega=\Omega_{{\rm MF}}+\Omega_{{\rm GF}}$, where 
\begin{equation}
\Omega_{{\rm GF}}=\frac{1}{V}\sum_{\bq}\int_{0}^{\infty}\frac{d\omega}{2\pi}\,\ln\frac{\det\mathbf{M}(\bq,i\omega)}{M_{11}^{(C)}(\bq,i\omega)M_{22}^{(C)}(\bq,i\omega)},\label{eq:OmGF}
\end{equation}
and $\mathbf{M}$ denotes the $2\times2$ inverse pair propagator
in the $(\varphi,\varphi^{*})$ basis \citep{SM}. Altermagnetism
enters $\mathbf{M}$ through the pair-breaking energies 
\begin{equation}
X_{\pm}\left(\mathbf{k},\mathbf{q}\right)=E_{\bk+\bq/2}+E_{\bk-\bq/2}\pm\lambda\frac{\hbar^{2}}{2m}(k_{x}q_{y}+k_{y}q_{x}),\label{eq:Xpm}
\end{equation}
but leaves the BCS coherence factors unchanged \citep{SM}. The pair-breaking
continuum starts at $\omega_{{\rm pb}}(\bq)=\min_{\bk}X_{\pm}(\mathbf{k},\mathbf{q})$,
whose minimum over $\bq$ is $2E_{g}$. For a given $\mu$, the number
equation $n=-\partial\Omega/\partial\mu$ is solved using the mean-field
gap \citep{He2015,Hu2006}. In two dimensions the resulting expression
reduces to a maximization over $\nu\equiv(\mu+\eB/2)/\eF$, with $\Delta^{2}=2\eB\eF\nu$
\citep{He2015,SM}.

The uniform superfluid terminates at the critical altermagnetic coupling
$\lambda_{c}$, determined either by the closing of the quasiparticle
gap at the self-consistent solution $(\mu,\Delta)$, such that $\lambda_{c}=\lambda_{g}$,
or by the loss of positivity of the static fluctuation matrix $\mathbf{M}(\bq,0)$
at a finite $\bq$. On the normal side, we use the Nozières-Schmitt-Rink
(NSR) approach \citep{NSR1985,Liu2006}, with the Thouless criterion
applied to pairing fluctuations at arbitrary momentum. The treatment
of the logarithmic tails in two dimensions, the Goldstone mode, the
anisotropic momentum integrals, and the determination of $\lambda_{c}$
are detailed in SM \citep{SM}.

\begin{figure}[t]
\begin{centering}
\includegraphics[width=0.5\textwidth]{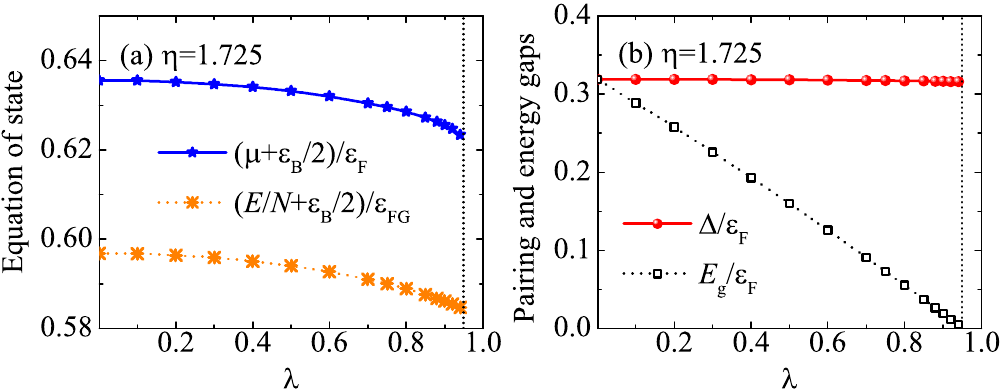}
\par\end{centering}
\begin{centering}
\includegraphics[width=0.5\textwidth]{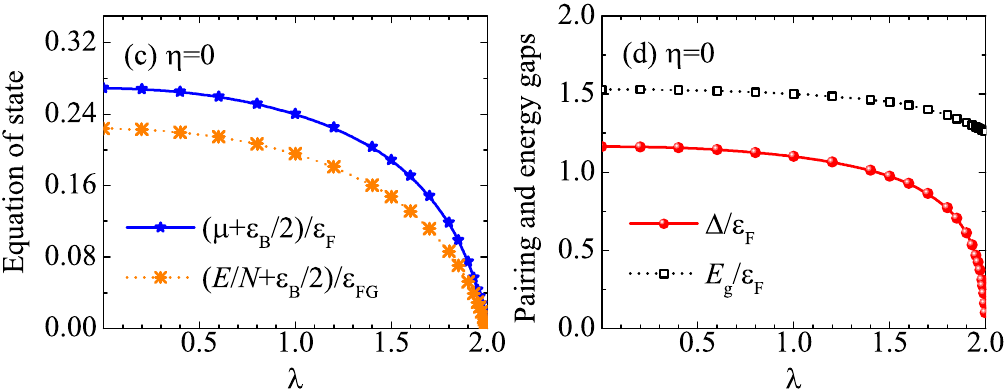}
\par\end{centering}
\centering{}\caption{Equation of state as a function of altermagnetic coupling on the BCS
side, $\eta=1.725$ ($\eB=0.08\eF$; top row), and at unitarity, $\eta=0$
(bottom row). (a),(c) $(\mu+\eB/2)/\eF$ and $(E/N+\eB/2)/\varepsilon_{FG}$,
where $\varepsilon_{FG}=\eF/2$ denotes the energy per particle of
an ideal Fermi gas. (b),(d) Pairing gap $\Delta$ and quasiparticle
energy gap $E_{g}$. The dotted line in the top row marks $\lambda_{c}=0.949$.
At unitarity the uniform superfluid remains stable up to $\lambda=2$.
We note that, at the mean-field level, all quantities except $E_{g}$
are independent of $\lambda$.}
\label{fig2}
\end{figure}

\textit{Equation of state at fixed couplings}. Figure \ref{fig2}
illustrates the dependence of the equation of state (EoS) on the altermagnetic
coupling $\lambda$ on the BCS side ($\eta=1.725$, i.e., $\eB=0.08\eF$)
and at unitarity ($\eta=0$). On the BCS side, quantum fluctuations
have a substantial effect on the phase boundary, shifting the critical
coupling from its mean-field value, $\lambda_{c}^{\mathrm{MF}}=0.769$
\citep{HuLiuLiu2025,SM}, to $\lambda_{c}^{\mathrm{GPF}}=0.949$.
Despite this pronounced shift, altermagnetism has only a modest effect
on the EoS in this regime. Even at $\lambda=0.94$, just below $\lambda_{c}=0.949$,
the binding-energy-subtracted chemical potential $\mu+\eB/2$ and
the pairing gap decreases by only $1.9\%$ and $1\%$, respectively.
By contrast, the quasiparticle energy gap decreases linearly with
$\lambda$, as described by Eq. (\ref{eq:Eg}), from $E_{g}=\Delta=0.32\eF$
to $5\times10^{-3}\eF$, and its closing determines the critical coupling
$\lambda_{c}$ on the BCS side.

At unitarity the behavior is reversed. The chemical potential is negative,
$\mu\simeq-\eF$, implying the absence of a Fermi surface. The quasiparticle
gap remains large, $E_{g}\ge|\mu|$, and does not close for any $\lambda<2$.
The EoS, however, is strongly affected by altermagnetism. As $\lambda\to2$
both $\mu+\eB/2$ and the energy per particle $E/N+\eB/2$, measured
relative to the molecule energy, decrease monotonically towards zero,
from $0.27\eF$ and $0.11\eF$ at $\lambda=0$. The pairing gap $\Delta$
is likewise suppressed. This behavior originates from the tendency
towards the formation of composite bosons, whose centre-of-mass motion
is governed by the sum of the two spin-resolved mass tensors. Using
$\xi_{\bk\sigma}+\mu=\tfrac{1}{2}\hbar^{2}\bk^{T}M_{\sigma}^{-1}\bk$
with $M_{\sigma}=mA_{\sigma}^{-1}$, Eq. (\ref{eq:A}) yields,
\begin{equation}
M_{\uparrow}+M_{\downarrow}=\frac{m}{s^{2}}\begin{pmatrix}1 & -\frac{\lambda}{2}\\
-\frac{\lambda}{2} & 1
\end{pmatrix}+\frac{m}{s^{2}}\begin{pmatrix}1 & \frac{\lambda}{2}\\
\frac{\lambda}{2} & 1
\end{pmatrix}=\frac{2m}{s^{2}}\,\mathbf{1}.\label{eq:MB}
\end{equation}
The off-diagonal components cancel, yielding an isotropic pair mass
$M_{B}=2m/s^{2}$, which diverges as $\lambda\to2$. In a 2D Bose
gas, the bosonic chemical potential scales as $\mu_{B}\propto n_{B}/M_{B}$,
up to logarithmic corrections \citep{He2015}. As a result, the bosonic
contribution to the energy is suppressed approximately by a factor
of $s^{2}$, whereas the molecular binding energy $\eB$ remains unaffected.
This suppression persists across the entire crossover, becoming most
pronounced on the BEC side, where it approaches the composite-boson
scaling factor $s^{2}$, and gradually vanishing towards the BCS side
\citep{SM}.

\emph{Phase diagram at the BEC-BCS crossover.} By evaluating the EoS
over a wide range of interaction strengths, we obtain the phase diagram
shown in Fig. \ref{fig1}. At the mean-field level, the critical altermagnetic
coupling $\lambda_{c}$ decreases monotonically from about $1.85$
at $\eta=0$ to zero in the deep BCS regime \citep{SM}. Quantum fluctuations
lead to two notable modifications. First, for $-1\leq\eta\lesssim0.5$,
including unitarity, the uniform superfluid remains stable up to $\lambda\to2$.
We have explicitly verified that this stability also persists in the
deep BEC regime. Second, on the BCS side, quantum fluctuations substantially
enhance $\lambda_{c}$, by a factor of approximately $1+1/(2\eta)$
in the deep BCS regime, with an even more pronounced enhancement near
unitarity. For instance, at $\eta=1.25$ the finite-momentum instability
threshold shifts from $\lambda_{c}^{{\rm MF}}=1.146$ to $\lambda_{c}^{{\rm GPF}}\simeq1.42$.
This enhancement stems from the fluctuation-induced reduction of the
chemical potential and the corresponding effective Fermi surface,
which requires a stronger altermagnetic splitting to destabilize the
paired state.

Along the critical line $\lambda_{c}(\eta)$, the uniform superfluid
is destabilized through two distinct mechanisms. For $\eta<\eta_{{\rm sw}}=1.865$,
a collective roton mode softens at a finite momentum $Q^{*}\sim k_{F}$
while the quasiparticle gap $E_{g}$ remains finite (blue solid line
in Fig. \ref{fig1}). For $\eta>\eta_{{\rm sw}}$, the quasiparticle
gap closes before the collective mode softening, such that $\lambda_{c}=\lambda_{g}$
(blue dashed line). The switch between these two mechanisms shifts
from $(\eta_{\mathrm{sw}}^{\mathrm{MF}},\lambda_{\mathrm{sw}}^{\mathrm{MF}})=(1.61,0.862)$
at mean-field level \citep{SM} to $(\eta_{\mathrm{sw}}^{\mathrm{GPF}},\lambda_{\mathrm{sw}}^{\mathrm{GPF}})=(1.865,0.827)$
within GPF theory. In both approaches, the switch occurs at nearly
the same ratio, $\mu/\Delta\simeq2.1$--$2.2$. The fluctuation-induced
reduction of the chemical potential shifts the attainment of this
ratio to larger $\eta$. Moreover, along $\lambda_{c}(\eta)$, the
minimal pair-breaking energy $2E_{g}$ decreases continuously to zero
as the switching point is approached from the finite-momentum roton
side. Within GPF theory, for instance, $2E_{g}=0.21\eF$ at $\eta=1$,
$0.010\eF$ at $1.6$, and $3.6\times10^{-4}\eF$ at $1.85$. Therefore,
the transition between the two destabilization mechanisms is continuous.

The diamond in Fig. \ref{fig1} marks the point $(\eta,\lambda)\simeq(0.78,1.82)$,
where the chemical potential $\mu$ changes sign along $\lambda_{c}$.
To the left of this point, $\mu<0$ along the critical line. The fermionic
dispersion then has its minimum at $\bk=0$, and Eq. (\ref{eq:Eg})
implies that the quasiparticle gap cannot close. Thus, gapless Bogoliubov
pockets and the gap-closing mechanism for destabilizing the uniform
superfluid are restricted to the region to the right of this point.
The uniform superfluid can be destabilized only through the roton
instability, while for $\eta\lesssim0.5$ it remains stable throughout
the entire range $\lambda<2$.

\begin{figure}[t]
\begin{centering}
\includegraphics[width=0.45\textwidth]{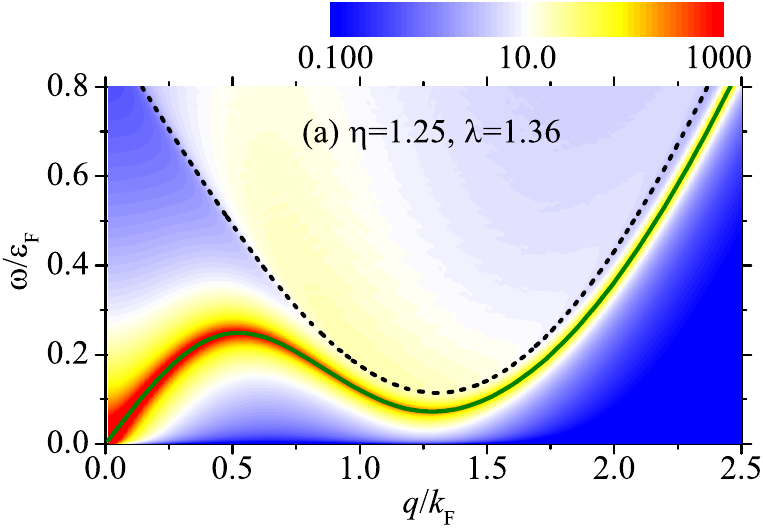} 
\par\end{centering}
\begin{centering}
\includegraphics[width=0.45\textwidth]{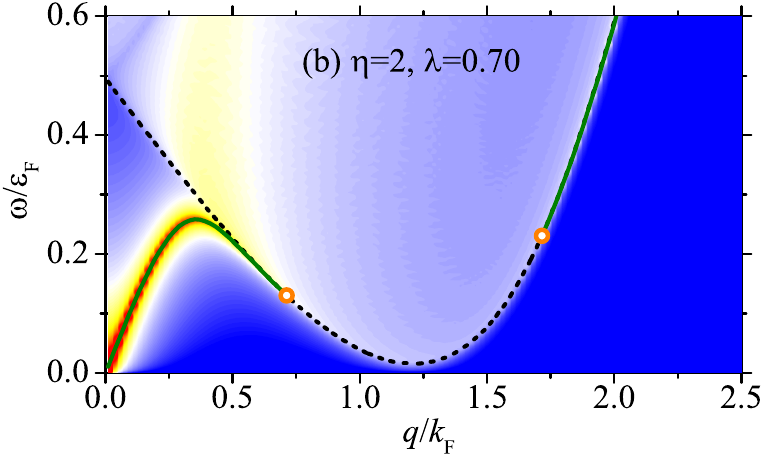} 
\par\end{centering}
\centering{}\caption{Phase-mode spectral function $A_{\theta}(\bq,\omega)={\rm Im}[\mathbf{M}^{-1}(\bq,\omega+i\delta)]_{\theta\theta}$
for $\bq$ along the $\hat{x}$ direction, plotted on a logarithmic
color scale with a spectral broadening $\delta=0.02\Delta$ for clarity
(see SM). The spectra are shown near $\lambda_{c}$ on the two instability
branches: (a) the finite-momentum-instability branch at $\eta=1.25$
and $\lambda=1.36$ ($\lambda_{c}=1.42$); and (b) the gap-closing
branch at $\eta=2$ and $\lambda=0.70$ ($\lambda_{c}=0.721$). White
dashed lines indicate the pair-breaking threshold $\omega_{\mathrm{pb}}(\mathbf{q})$,
while green lines trace the phonon/roton pole. Open circles in (b)
mark the two endpoints of the bound collective mode, where it merges
into the continuum at $q\simeq0.71k_{F}$ and re-emerges at $q\simeq1.72k_{F}$.}
\label{fig3}
\end{figure}

\begin{figure}[t]
\centering{}\includegraphics[width=0.45\textwidth]{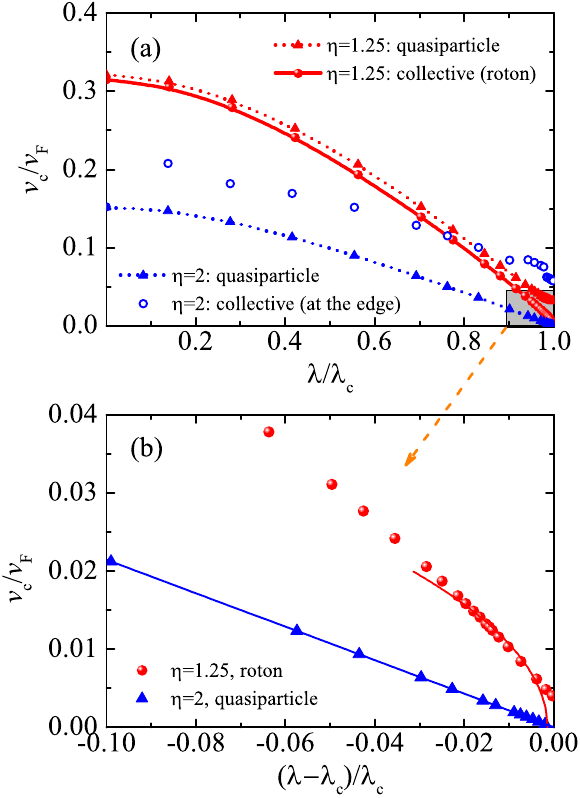}
\caption{Landau critical velocity $v_{c}$ of the uniform GPF superfluid for
flow along the $\hat{x}$ direction, in units of $v_{F}=\hbar k_{F}/m$.
(a) Collective-mode (phonon/roton) and quasiparticle (pair-breaking)
limits versus $\lambda/\lambda_{c}$ on the finite-momentum-instability
branch ($\eta=1.25$, red) and the gap-closing branch ($\eta=2$,
blue). On the gap-closing branch, the collective mode is only weakly
bound below the continuum and disappears where the continuum edge
develops a dip. The momentum corresponding to the collective-mode
minimum consequently switches between the two endpoints of this dip
{[}open circles in Fig. \ref{fig3}(b){]}, and the data are therefore
plotted without connecting lines. (b) $v_{c}$ as a function of $(\lambda-\lambda_{c})/\lambda_{c}$
in the vicinity of the critical coupling. Lines indicate the square-root
scaling, $v_{c}\propto(\lambda_{c}-\lambda)^{1/2}$, on the roton
branch, fitted over $0.98<\lambda/\lambda_{c}<0.998$, and a linear
fit on the gap-closing branch.}
\label{fig4}
\end{figure}

Beyond $\lambda_{c}$, the uniform superfluid is replaced by a finite-momentum
paired state. At the mean-field level, the transition at $\lambda_{c}$
is continuous, leading either to a pair-density-wave state with a
nonzero uniform component or to a Fulde-Ferrell state with a small
pairing momentum \citep{HuLiuLiu2025}. The FFLO state subsequently
transitions to the normal phase at $\lambda_{{\rm FFLO}}$ (red solid
line), determined from the NSR Thouless criterion. Deep in the BCS
regime, $\lambda_{{\rm FFLO}}$ lies just above $\lambda_{c}$, and
for $\eta\ge3$ the two boundaries are nearly indistinguishable within
our numerical resolution. Remarkably, as $\lambda\to2$ the density
of states diverges as $\propto1/s$ owing to the increasingly elongated
Fermi surfaces, giving rise to a re-entrant pairing instability of
the normal state at $\lambda_{{\rm re}}$ (purple dot-dashed line).
Consequently, the paired state re-emerges near the maximal altermagnetic
coupling, confining the normal phase to a closed pocket. The tip of
this pocket, where $\lambda_{{\rm FFLO}}$ and $\lambda_{{\rm re}}$
intersect, is located at $(\eta,\lambda)=(1.804,1.347)$ within NSR
theory, compared with $(1.516,1.386)$ at mean field level \citep{SM}.
Quantum fluctuations thus shift $\lambda_{{\rm FFLO}}$ upward and
$\lambda_{{\rm re}}$ downward, narrowing the normal-state pocket
from both sides.

\textit{Two instability mechanisms}\textsl{. }The two branches of
$\lambda_{c}$ are best understood from their excitation spectrum.
Figure \ref{fig3} shows the phase-mode spectral function $A_{\theta}(\bq,\omega)={\rm Im}[\mathbf{M}^{-1}(\bq,\omega+i0^{+})]_{\theta\theta}$,
corresponding to the imaginary part of the phase-phase fluctuation
propagator (defined in the SM \citep{SM}), at $\bq\parallel\hat{x}$
and $\lambda/\lambda_{c}\simeq0.96$ for each branch. On the finite-momentum
roton branch {[}$\eta=1.25$, Fig. \ref{fig3}(a){]}, the phase mode
initially exhibits a linear phonon dispersion, reaches a maximum of
$0.25\eF$ at $q\simeq0.5k_{F}$, and subsequently drops to a pronounced
roton minimum, $\omega_{r}=0.072\eF$ at $Q^{*}\simeq1.27k_{F}$.
This roton lies well below the pair-breaking continuum, whose threshold
reaches a minimum of $0.114\eF$ at the same momentum, and thus represents
a well-defined, undamped collective excitation. As $\lambda\to\lambda_{c}$,
the roton softens continuously to zero energy. The static phase stiffness
at $Q^{*}$ turns negative, signaling the instability of the uniform
state toward a phase modulation with wave vector $Q^{*}$. This collective
soft-mode instability occurs while the fermionic excitation spectrum
remains fully gapped. In contrast, on the gap-closing branch {[}$\eta=2$,
Fig. \ref{fig3}(b){]}, the phonon reaches a maximum of $0.26\eF$
at $q\simeq0.35k_{F}$ and merges into the continuum at $q\simeq0.71k_{F}$.
It re-emerges as a weakly bound state only at $q\simeq1.72k_{F}$
{[}open circles in Fig. \ref{fig3}(b){]}. At the same time, the continuum
edge itself reaches $2E_{g}=0.016\eF$ at $q\simeq1.2k_{F}$. Unlike
the finite-momentum roton branch, no isolated roton minimum develops
below the continuum. The low-energy spectral weight at finite momentum
is instead dominated by the pair-breaking continuum, indicating that
the instability on this branch is driven by the closing of the fermionic
excitation gap.

The two mechanisms can be unified within the Landau criterion. A superflow
with velocity $\mathbf{v}_{s}=\hbar\nabla\theta/M_{B}$, where $\theta$
is the phase of the order parameter and $M_{B}=2m/s^{2}$ the pair
mass defined in Eq. (\ref{eq:MB}), Doppler-shifts each excitation
with momentum $\hbar\mathbf{Q}$ by $\hbar\mathbf{Q}\cdot\mathbf{v}_{s}$.
The uniform superfluid remains stable as long as all excitation energies
are positive, which requires $v_{s}<v_{c}$, where the Landau critical
velocity is defined as, $v_{c}=\min_{\mathbf{Q}}\omega(\mathbf{Q})/(\hbar Q)$.
The minimization involves two distinct limits, running over the collective-mode
spectrum (phonon and roton) and the pair-breaking continuum, respectively.
Figure \ref{fig4}(a) shows the resulting critical velocities for
superflow along $\hat{x}$, in units of $v_{F}=\hbar k_{F}/m$. Along
the finite-momentum roton branch (i.e., $\eta=1.25$), the collective-mode
limit is always lower than the quasiparticle limit, decreasing to
$0.004v_{F}$ at $\lambda/\lambda_{c}=0.9996$, while the quasiparticle
limit stays near $0.03v_{F}$. On the gap-closing branch ($\eta=2$),
the quasiparticle limit is always the lower one and vanishes linearly,
$v_{c}\propto\lambda_{g}-\lambda$ {[}Fig. \ref{fig4}(b){]}. The
collective mode on this branch stays close to the continuum edge and
well above the quasiparticle limit.

The Landau critical velocity therefore provides a unified description
for the two instability mechanisms: the uniform superfluid terminates
when $v_{c}\to0$, either through roton softening or quasiparticle
gap closure. The critical scaling, however, differs between the two
branches. Along the gap-closing branch $v_{c}\propto E_{g}\propto\lambda_{c}-\lambda$,
as discussed above. On the roton branch, the roton gap satisfies $\omega_{r}^{2}\propto\nu_{c}-\nu$,
where $\nu_{c}(\lambda)$ denotes the stability threshold of the static
fluctuation matrix (see SM \citep{SM} for details). As $\nu_{c}-\nu$
decreases linearly with $\lambda$, it yields the soft-mode scaling,
$v_{c}\propto\omega_{r}\propto(\lambda_{c}-\lambda)^{1/2}$. This
square-root scaling approximately describes our numerical results
over the range $0.98<\lambda/\lambda_{c}<0.998$.

\textit{Conclusions}. In summary, we have established the zero-temperature
phase diagram of a two-dimensional $s$-wave superfluid with $d$-wave
altermagnetic spin splitting across the BEC-BCS crossover using Gaussian
pair-fluctuation theory beyond mean-field. Quantum fluctuations qualitatively
reshape the phase diagram, substantially extending the stability of
the uniform superfluid against FFLO pairing and confining the normal
state to a closed pocket on the BCS side, bounded by FFLO and re-entrant
pairing transitions. Their effects on the equation of state are particularly
pronounced near unitarity and in the BEC regime, revealing the importance
of pairing fluctuations in altermagnetic superfluidity beyond weak
coupling. We further identify two distinct mechanisms for the onset
of FFLO order: softening of a finite-momentum roton in the collective
phase-mode spectrum near the crossover and quasiparticle gap closing
deep in the BCS regime. Both lead to a vanishing Landau critical velocity,
providing a unified criterion for the instability of the uniform superfluid.
The roton softening, occurring at a momentum of order $k_{F}$ while
the fermionic spectrum remains gapped, offers a particularly striking
signature of fluctuation-driven FFLO instability. It can be probed
in ultracold Fermi gases with engineered altermagnetic dispersions
\citep{Das2024}, through Bragg spectroscopy of the density response
or measurements of the critical velocity in stirring experiments \citep{Miller2007,Weimer2015}.
Our findings establish quantum fluctuations as a key ingredient in
altermagnetic superfluidity and point to strong-coupling Fermi gases
as a promising platform for exploring FFLO physics.
\begin{acknowledgments}
This research was supported by the Australian Research Council's (ARC)
Discovery Program, Grants Nos. DP240100248 (X.-J.L.) and DP240101590
(H.H.).
\end{acknowledgments}

\section*{Supplemental Material}

\subsection*{Mean-field theory}

\label{sec:mf} To describe both the uniform superfluid and its instability
towards the finite-momentum pairing, we take a pairing field with
momentum $\mathbf{q}$ in the Fulde-Ferrell form, $\Delta(\mathbf{r})=\Delta e^{i\mathbf{q}\cdot\mathbf{r}}$.
The uniform superfluid state is recovered at $\mathbf{q}=0$. Introducing
the Nambu spinor, $\psi_{\bk}=(c_{\bk+\bq/2,\uparrow},\,c_{-\bk+\bq/2,\downarrow}^{\dagger})^{T}$,
the mean-field Hamiltonian takes the form \citep{HuLiuLiu2025}, 
\begin{multline}
H_{{\rm MF}}=\sum_{\bk}\xi_{-\bk+\bq/2,\downarrow}-\frac{V\Delta^{2}}{g}\\
+\sum_{\bk}\psi_{\bk}^{\dagger}\big(A_{\bk}\tau_{z}+\Delta\tau_{x}+B_{\bk}\tau_{0}\big)\psi_{\bk},\label{eq:HMF}
\end{multline}
where,
\begin{align}
A_{\bk} & =\tfrac{1}{2}\big[\xi_{\bk+\bq/2,\uparrow}+\xi_{-\bk+\bq/2,\downarrow}\big]\nonumber \\
 & =k^{2}+\frac{q^{2}}{4}-\mu+\frac{\lambda}{2}(k_{x}q_{y}+k_{y}q_{x}),\nonumber \\
B_{\bk} & =\tfrac{1}{2}\big[\xi_{\bk+\bq/2,\uparrow}-\xi_{-\bk+\bq/2,\downarrow}\big]\nonumber \\
 & =\bk\cdot\bq+\lambda k_{x}k_{y}+\frac{\lambda}{4}q_{x}q_{y}.\label{eq:AB}
\end{align}
Here, we have used the units $\hbar^{2}/2m=k_{F}=\eF=1$. The expressions
of $A_{\bk}$ and $B_{\bk}$ follow by expanding $\xi_{\bk+\bq/2,\uparrow}=(\bk+\bq/2)^{2}-\mu+\lambda(k_{x}+q_{x}/2)(k_{y}+q_{y}/2)$
and $\xi_{-\bk+\bq/2,\downarrow}=(\bk-\bq/2)^{2}-\mu-\lambda(k_{x}-q_{x}/2)(k_{y}-q_{y}/2)$
and taking half the sum and half the difference.

\begin{figure}[t]
\centering{}\includegraphics[width=0.5\textwidth]{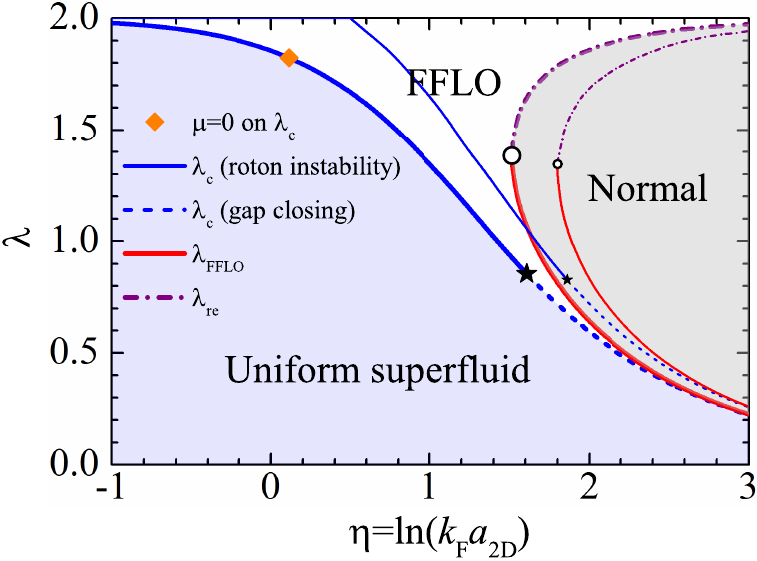}
\caption{Zero-temperature mean-field phase diagram (bold lines), arranged in
the same manner as in Fig. 1 of the main text. Blue: critical coupling
$\lambda_{c}$ of the uniform superfluid, set by a finite-momentum
instability (solid) or by the closing of the quasiparticle gap (dashed).
Bold star: switch at $(\eta,\lambda)\simeq(1.61,0.86)$. Diamond:
$\mu=0$ on $\lambda_{c}$. Red and purple: $\lambda_{{\rm FFLO}}$
and the re-entrant pairing line $\lambda_{{\rm re}}$, which enclose
the normal pocket (grey) with its tip at $(1.516,1.386)$ (bold open
circle). To make a comparison with the GPF/NSR results in Fig. 1 of
the main text, we draw the phase boundaries from the GPF/NSR using
thin lines, small star and small circle.}
\label{figS1}
\end{figure}

In the mean-field Hamiltonian, $B_{\bk}\tau_{0}$ commutes with all
the other terms. We can then easily find the eigenvalues, $B_{\bk}\pm E_{\bk}$
with $E_{\bk}=\sqrt{A_{\bk}^{2}+\Delta^{2}}$. In other words, the
two quasiparticle energies are $E_{\bk}^{\pm}=E_{\bk}\pm B_{\bk}$.
By diagonalizing and summing over the quasiparticle occupations, we
obtain the grand thermodynamic potential ($\alpha\equiv\eB/\eF$),
\begin{multline}
\Omega_{{\rm MF}}=\frac{1}{V}\sum_{\bk}\Big[A_{\bk}-E_{\bk}+\frac{\Delta^{2}}{2k^{2}+\alpha}\\
-T\ln\big(1+e^{-E_{\bk}^{+}/T}\big)-T\ln\big(1+e^{-E_{\bk}^{-}/T}\big)\Big].\label{eq:OmMFq}
\end{multline}
Here, $1/g$ has been replaced by $-V^{-1}\sum_{\bk}(2k^{2}+\alpha)^{-1}$
using the regularization relation in two dimensions \citep{He2015},
and $B_{\bk}$ from the ground-state energy has disappeared against
the constant term of Eq. (\ref{eq:HMF}), since $\xi_{-\bk+\bq/2,\downarrow}=A_{\bk}-B_{\bk}$.
At zero temperature, the last two terms in $\Omega_{\mathrm{MF}}$
become $\sum_{\bk}\sum_{\pm}E_{\bk}^{\pm}\,\theta(-E_{\bk}^{\pm})$,
where $\theta(x)$ is the step function. They contribute only when
a quasiparticle branch becomes negative, i.e., in the gapless BCS
state or in the FF state. In the former case, for $\bq=0$ we have
$A_{\bk}=k^{2}-\mu$ and $B_{\bk}=\lambda k_{x}k_{y}$. If $E_{\bk}^{\pm}>0$
everywhere, $\lambda$ drops out of Eq. (\ref{eq:OmMFq}) at zero
temperature. The gap equation $\partial\Omega_{{\rm MF}}/\partial\Delta=0$
and the number equation $n=-\partial\Omega_{{\rm MF}}/\partial\mu$
then become \citep{He2015}
\begin{align}
 & \frac{1}{V}\sum_{\bk}\Big[\frac{1}{2E_{\bk}}-\frac{1}{2k^{2}+\alpha}\Big]=0,\nonumber \\
 & n=\frac{1}{V}\sum_{\bk}\Big(1-\frac{k^{2}-\mu}{E_{\bk}}\Big).\label{eq:gapnum}
\end{align}
Using $V^{-1}\sum_{\bk}=(4\pi)^{-1}\int_{0}^{\infty}d\varepsilon$
with $\varepsilon=k^{2}$, the gap equation gives rise to $\ln[(\sqrt{\mu^{2}+\Delta^{2}}-\mu)/\alpha]=0$,
i.e., $\sqrt{\mu^{2}+\Delta^{2}}=\mu+\alpha$, leading to $\Delta^{2}=2\alpha(\mu+\alpha/2)$.
The number equations gives $n=(\mu+\sqrt{\mu^{2}+\Delta^{2}})/4\pi$.
In our units, $n=1/2\pi$, this expression becomes, $\mu+\sqrt{\mu^{2}+\Delta^{2}}=2$.
As a result, we obtain, $\mu=1-\alpha/2$ and $\Delta=\sqrt{2\alpha}$.
Recovering the units, we find that $\mu=\eF-\eB/2$ and $\Delta=\sqrt{2\eB\eF}$,
independent of $\lambda$ \citep{He2015}. The chemical potential
vanishes at $\alpha=2$, i.e., at $\eta=\tfrac{1}{2}\ln(8/\alpha)-\gamma=\tfrac{1}{2}\ln4-\gamma=0.116$
(see. i.e., the diamond in Fig. \ref{figS1}).

\subsubsection*{Mean-field phase diagram}

Figure \ref{figS1} shows the mean-field phase diagram, arranged in
the same way as in Fig. 1 of the main text. Bold lines are the mean
field results, while thin lines repeat the GPF critical lines and
the NSR boundaries of the normal pocket, to make a comparison. 

From Eq. (2) of the main text, the uniform superfluid becomes gapless
at $\lambda_{g}=2\Delta/\sqrt{\mu^{2}+\Delta^{2}}$ for $\mu>0$.
Using $\mu=1-\alpha/2$ and $\Delta=\sqrt{2\alpha}$, this gives a
closed form,
\begin{equation}
\lambda_{g}^{{\rm MF}}=\frac{2\sqrt{2\alpha}}{1+\alpha/2}\qquad(\alpha<2).\label{eq:lgmf}
\end{equation}
At $\alpha=0.08$ (or $\eta\simeq1.725$), we find $\lambda_{g}^{{\rm MF}}=0.769$,
in agreement with the earlier result \citep{HuLiuLiu2025}. The uniform
saddle point can also become unstable to a modulation of the order
parameter with wave vector $\bq$, when the one of the eigenvalues
of the static fluctuation matrix $\mathbf{M}(\bq,0)$ of Sec. \ref{sec:gpf}
(see below), evaluated at the mean-field solution, becomes negative.
The fluctuation matrix is the Hessian of $\Omega_{{\rm MF}}$ with
respect to the pair-fluctuation $\varphi_{\bq}$. Let us suppose that
this finite-momentum instability occurs at an altermagnetic coupling
$\lambda_{q}^{{\rm MF}}$. The mean-field $\lambda_{c}$ then is the
smaller of $\lambda_{g}^{{\rm MF}}$ and $\lambda_{q}^{{\rm MF}}$.
As readily seen in Fig. \ref{figS1}, the finite-momentum branch extends
from the BEC side, where $\lambda_{c}^{{\rm MF}}=1.978$ at $\eta=-1$
and $1.855$ at unitarity, to a switch point at $(\eta,\lambda)\simeq(1.61,0.86)$.
Beyond this switch point, the energy gap closes first.

In the normal state ($\Delta=0$), the two spin dispersions are ellipses
with density of states $1/(4\pi s)$ per spin. At zero temperature,
the number equation $n=2\mu/(4\pi s)$ leads to $\mu_{N}=s\,\eF$.
The normal state is unstable to finite-momentum pairing with momentum
$\bq$ when the coefficient of $\Delta^{2}$ in Eq. (\ref{eq:OmMFq})
becomes negative. Expanding Eq. (\ref{eq:OmMFq}) to order $\Delta^{2}$
at $\mu=\mu_{N}$ gives rise to, 
\begin{align}
\frac{\partial\Omega_{{\rm MF}}}{\partial\Delta^{2}}\Big|_{\Delta=0} & =-G(\bq),\nonumber \\
G(\bq) & =\frac{1}{V}\sum_{\bk}\Big[\frac{1-f(A_{\bk}+B_{\bk})-f(A_{\bk}-B_{\bk})}{2A_{\bk}}\nonumber \\
 & \qquad\qquad-\frac{1}{2k^{2}+\alpha}\Big],\label{eq:thouless}
\end{align}
where $f$ is the Fermi-Dirac distribution function and $A_{\bk}\pm B_{\bk}$
are the normal-state energies $\xi_{\bk+\bq/2,\uparrow}$ and $\xi_{-\bk+\bq/2,\downarrow}$.
Finite-momentum pairing occurs when $\max_{\bq}G(\bq)>0$. On the
BCS side, by increasing $\lambda$ at fixed $\eta$, $\max_{\bq}G$
first changes sign at $\lambda_{{\rm FFLO}}$ to become negative,
at which the FFLO state gives way to the normal state. Close to $\lambda=2$,
however, it becomes positive again at the re-entrant coupling $\lambda_{{\rm re}}$.
This is because the density of states $\propto1/s$ diverges, and
the pair susceptibility increases rapidly. In the mean-field theory,
the two lines ($\lambda_{{\rm FFLO}}$ and $\lambda_{{\rm re}}$)
meet at the tip of the normal pocket, $(1.516,1.386)$.

To have a comparison with the GPF/NSR phase diagram in Fig. 1 of the
main text, we note that, pair fluctuations (a) remove the finite-momentum
instability on the BEC side and at unitarity, where mean field predicts
$\lambda_{c}<2$; (b) enhance $\lambda_{c}$ on the BCS side; (c)
move the switch point from $(1.61,0.86)$ to $(1.865,0.827)$; (d)
move the quasiparticle gap-closing point $\mu=0$ on $\lambda_{c}$
from $(0.116,1.82)$ to $(0.78,1.82)$, because fluctuations lower
the chemical potential; and finally (e) shrink the normal pocket,
whose tip moves from $(1.516,1.386)$ to $(1.804,1.347)$.

\subsection*{Gaussian pair-fluctuation theory}

\label{sec:gpf} The Gaussian fluctuation contribution to the zero-temperature
thermodynamic potential is,
\begin{equation}
\Omega_{{\rm GF}}=\frac{1}{V}\sum_{\bq}\int_{0}^{\infty}\frac{d\omega}{2\pi}\,\ln\frac{\det\mathbf{M}(\bq,i\omega)}{M_{11}^{(C)}(\bq,i\omega)\,M_{22}^{(C)}(\bq,i\omega)}.\label{eq:SOmGF}
\end{equation}
As discussed in detail in Refs. \citep{He2015,Diener2008}, the denominator,
built with neglecting the $v^{2}v^{2}$ parts of the matrix elements
$M_{11}$ and $M_{22}$ (see below), implements the convergence factor
of the bosonic Matsubara sum. The $2\times2$ fluctuation matrix in
the $(\varphi,\varphi^{*})$ basis has the matrix elements \citep{He2015,Diener2008},
\begin{align}
M_{11} & =-\frac{1}{g}+\frac{1}{V}\sum_{\bk}\Big[\frac{u_{1}^{2}u_{2}^{2}}{i\omega-X_{+}}-\frac{v_{1}^{2}v_{2}^{2}}{i\omega+X_{-}}\Big],\nonumber \\
M_{22} & =-\frac{1}{g}+\frac{1}{V}\sum_{\bk}\Big[\frac{v_{1}^{2}v_{2}^{2}}{i\omega-X_{+}}-\frac{u_{1}^{2}u_{2}^{2}}{i\omega+X_{-}}\Big],\nonumber \\
M_{12} & =\frac{1}{V}\sum_{\bk}u_{1}v_{1}u_{2}v_{2}\Big[\frac{1}{i\omega+X_{-}}-\frac{1}{i\omega-X_{+}}\Big],\label{eq:M}
\end{align}
where the labels 1 and 2 refer to $\bk\pm\bq/2$, respectively, and
$u_{i}^{2},v_{i}^{2}=\tfrac{1}{2}(1\pm\xi_{i}/E)$ with $i=1,2$ are
the usual BCS coherence factors, and 
\begin{align}
X_{\pm} & =E_{\bk+\bq/2}+E_{\bk-\bq/2}\pm\delta J,\nonumber \\
\delta J & =J_{\bk+\bq/2}-J_{\bk-\bq/2}=\lambda\frac{\hbar^{2}}{2m}(k_{x}q_{y}+k_{y}q_{x}).\label{eq:Xpm-1}
\end{align}
Altermagnetism enters the fluctuation matrix only through $\pm\delta J$
in the pair-breaking energies $X_{\pm}$. It does not enter the coherence
factors. A pair-breaking excitation with momentum $\bq$ consists
of an $\uparrow$-type quasiparticle at $\bk+\bq/2$ and a $\downarrow$-type
quasiparticle at $\bk-\bq/2$ (energies $E_{\bk}^{\pm}=E_{\bk}\pm J_{\bk}$).
Therefore, the pair-breaking continuum starts at $\omega_{{\rm pb}}(\bq)=\min_{\bk}(X_{+},X_{-})$.
Its absolute minimum over $\bq$ is $2E_{g}$. At $\bq=0$ and $\omega=0$,
the gap equation $\partial\Omega_{{\rm MF}}/\partial\Delta=0$ ensures
that $M_{11}=M_{12}$, and consequently $\det\mathbf{M}=0$. This
is the well-celebrated Goldstone theorem. At small momentum $q$,
the phase mode is a phonon with isotropic velocity $c=v_{F}\sqrt{s^{2}\nu/2}$,
where $\nu\equiv(\mu+\eB/2)/\eF$.

The density can be calculated from the number equation $n=-\partial\Omega/\partial\mu$,
evaluated at the mean-field gap for each $\mu$ \citep{He2015,Diener2008}.
In two dimensions it is convenient to follow the procedure in Ref.
\citep{He2015} and parametrize the saddle point by $\nu\equiv(\mu+\eB/2)/\eF$,
so that $\Delta^{2}=2\eB\eF\nu$. The number equation then reduces
to a maximization over $\nu$ of the dimensionless energy per particle
$(E/N+\eB/2)/\varepsilon_{FG}=2\nu-\nu^{2}+\Omega_{{\rm GF}}(\nu)/(n\varepsilon_{FG})$,
with $\varepsilon_{FG}=\eF/2$ \citep{He2015}. The optimum $\nu^{*}$
gives the chemical potential, the gap $\Delta=\sqrt{2\eB\eF\nu^{*}}$
and the energy. In the mean field theory, $\nu^{*}=1$, independent
on the interaction parameter.

\subsubsection{Phonon spectral function}

To understand the collective modes, we write the (complex) pair fluctuation
field as $\varphi=(a+i\theta)/\sqrt{2}$ \citep{Zhao2026}. Here $a$
is the amplitude fluctuation and $\theta$ the phase fluctuation,
in units of the pairing gap $\Delta$. Both of them are real fields
in imaginary time. We then can rewrite the Gaussian action $\frac{1}{2}\sum_{q}(\varphi_{q}^{*},\varphi_{-q})\,\mathbf{M}(q)\,(\varphi_{q},\varphi_{-q}^{*})^{T}$
in the form $\frac{1}{2}\sum_{q}(a_{-q},\theta_{-q})\,\mathbf{M}^{a\theta}(q)\,(a_{q},\theta_{q})^{T}$,
with 
\begin{align}
M_{aa} & =\tfrac{1}{2}(M_{11}+M_{22})+M_{12},\nonumber \\
M_{\theta\theta} & =\tfrac{1}{2}(M_{11}+M_{22})-M_{12},\nonumber \\
M_{a\theta} & =-M_{\theta a}=\tfrac{i}{2}(M_{11}-M_{22}).\label{eq:Mat}
\end{align}
These expressions are obtained by inserting $\varphi=(a+i\theta)/\sqrt{2}$
and $\varphi^{*}=(a-i\theta)/\sqrt{2}$ into the Gaussian action and
collecting the coefficients of $aa$, $\theta\theta$ and $a\theta$.
The determinant is independent on the choice of fields \citep{Zhao2026}:
\begin{align*}
 & M_{aa}M_{\theta\theta}-M_{a\theta}M_{\theta a}\\
 & \quad=\tfrac{1}{4}(M_{11}+M_{22})^{2}-M_{12}^{2}-\tfrac{1}{4}(M_{11}-M_{22})^{2}\\
 & \quad=M_{11}M_{22}-M_{12}^{2}.
\end{align*}
The Goldstone mode lives in the phase channel. This is readily seen
in the long wavelength limit : at $\bq=0$, $\omega=0$, $M_{11}=M_{22}=M_{12}$,
so $M_{\theta\theta}=0$ while $M_{aa}=2M_{12}>0$. By inverting the
$2\times2$ matrix, we find the phase-phase propagator by neglecting
the possible channel coupling, 
\begin{equation}
\big[\mathbf{M}^{-1}(\bq,i\omega)\big]_{\theta\theta}=\frac{M_{aa}(\bq,i\omega)}{\det\mathbf{M}(\bq,i\omega)}.\label{eq:Mtt}
\end{equation}
The \emph{phase spectral function} shown in Fig. 3 of the main text
is its retarded imaginary part (up to an unimportant pre-factor),
\begin{equation}
A_{\theta}(\bq,\omega)={\rm Im}\big[\mathbf{M}^{-1}(\bq,i\omega\to\omega+i\delta)\big]_{\theta\theta},\label{eq:Atheta}
\end{equation}
obtained by analytic continuation of Eqs. (\ref{eq:M}) and (\ref{eq:Mtt}),
with a small broadening $\delta=0.02\Delta$ for better illustration.
Below the pair-breaking continuum $\omega_{{\rm pb}}(\bq)$, all matrix
elements are real for $\delta\to0$. $A_{\theta}$ is then a Lorentzian
of width $\delta$ at the collective-mode frequency $\omega(\bq)$,
defined by $\det\mathbf{M}(\bq,\omega)=0$. This gives the phonon
at small $q$ and the roton at $Q^{*}$. Above the continuum the matrix
elements acquire imaginary parts and $A_{\theta}$ is a broad distribution.
The amplitude spectral function can be defined in a similar way: $A_{a}={\rm Im}[\mathbf{M}^{-1}]_{aa}$,
with $[\mathbf{M}^{-1}]_{aa}=M_{\theta\theta}/\det\mathbf{M}$.

\begin{figure*}[t]
\centering{}\includegraphics[width=1\textwidth]{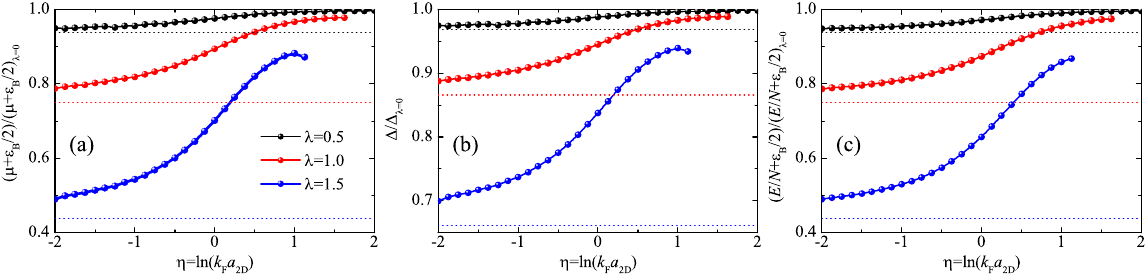}
\caption{Equation of state across the BEC-BCS crossover at $\lambda=0.5$,
$1$ and $1.5$, relative to the non-altermagnetic values: (a) shifted
chemical potential $\mu+\eB/2$, (b) pairing gap $\Delta$, (c) energy
per particle $E/N+\eB/2$. Dashed lines indicate the composite-boson
limits $s^{2}$, $s$ and $s^{2}$, with $s^{2}=1-\lambda^{2}/4$.}
\label{figS2}
\end{figure*}

\subsection*{Numerical considerations}

Let us now discuss the points that need to take care in numerical
calculations. 

(i) \emph{Logarithmic tails.} In two dimensions the integrand of Eq.
(\ref{eq:SOmGF}) decays as $1/[\omega\ln^{2}(\omega/\omega_{A})]$
at large $\omega$, where $\omega_{A}$ is a characteristic frequency.
This is because $M_{11}\simeq(8\pi)^{-1}\ln(\omega/\omega_{A})$ while
$\omega\,{\rm Im}M_{11}\to$ const. A cutoff at $\omega_{\max}=10^{2}\eF$
will lead to 17\% error in determining $\Omega_{{\rm GF}}$ near unitarity.
To overcome this slow-decaying tail, we account for the tail contribution
beyond $\omega_{\max}$ analytically, together with the large-$k$
parts of the $\bk$ sums, including the leading $\delta J^{2}$ correction.

(ii) \emph{Goldstone mode.} We replace $1/g$ in Eqs. (\ref{eq:M})
using the gap equation, so that $\det\mathbf{M}(0,0)=0$ holds exactly
on the discrete $\bk$ grid. 

(iii) \emph{Anisotropy.} The integrand depends on the direction of
$\bq$. We integrate $\phi_{\bq}$ over $[0,\pi/4]$ and use the $C_{4v}$
symmetry of the pair spectrum, which combines the lattice rotations
and mirrors with the exchange of the two spin labels. The $\bk$ sums
use polar grids clustered at $k_{\mu}=$$\left|\bk\pm\bq/2\right|$.

(iv) \emph{Stability.} The Gaussian pair fluctuation theory is meaningful
only if the saddle point is a local minimum. We check that the static
matrix $\mathbf{M}(\bq,0)$ is positive definite for all $\bq$ (phase,
amplitude and their coupling) and that the quasiparticle spectrum
stays gapped. The end of this region defines $\lambda_{c}$. It is
reached either when $E_{g}\to0$ at the self-consistent $(\mu^{*},\Delta^{*})$,
so that $\lambda_{c}=\lambda_{g}$, or when the static phase stiffness
becomes negative at a finite $\bq$, giving $\lambda_{c}=\lambda_{q}$.

(v) \emph{Normal state.} For the normal side of the phase diagram
we use the Nozières-Schmitt-Rink (NSR) theory \citep{NSR1985,Liu2006},
the normal-state counterpart of GPF theory. We determine the chemical
potential from the NSR number equation and then apply the Thouless
criterion for pairing at any momentum.

\subsection*{Equation of state across the crossover}

Figure \ref{figS2} shows how altermagnetism modifies the equation
of state across the whole BEC-BCS crossover, at $\lambda=0.5$, $1$
and $1.5$. We plot the ratios of the shifted chemical potential,
the pairing gap and the energy per particle measured from the molecule
energy to their values at $\lambda=0$. The suppression due to altermagnetism
is largest on the BEC side and nearly disappears on the BCS side. 

On the BEC side the ratios approach the composite-boson values $s^{2}$
for $\mu+\eB/2$ and $E/N+\eB/2$, and $s$ for $\Delta$, which follow
from the pair mass $M_{B}=2m/s^{2}$ {[}see Eq. (6) of the main text{]}
and from $\Delta^{2}=2\eB\eF\nu^{*}$. At $\eta=-2$ and $\lambda=1.5$
the ratio for $\mu+\eB/2$ is $0.49$, against the limiting value
$s^{2}=0.44$. The remaining difference is probably due to the slow
logarithmic dependence of the two-dimensional boson-boson interaction
on the boson mass \citep{He2015}. Towards the BCS side the ratios
nearly becomes unity, and the curves end at the last stable point
below $\lambda_{c}(\eta)$. This is because, on the BCS side the altermagnetic
splitting averages out in the pairing, as in the mean field theory,
and the pair fluctuation contribution is too small to change thermodynamics.
The crossover is therefore the place where altermagnetism changes
the thermodynamics most strongly, through the strong pair fluctuations.

\begin{thebibliography}{99}
\bibitem{Hayami2019} S. Hayami, Y. Yanagi, and H. Kusunose, Momentum-dependent
spin splitting by collinear antiferromagnetic ordering, J. Phys. Soc.
Jpn. \textbf{88}, 123702 (2019). 

\bibitem{Smejkal2022a} L. Šmejkal, J. Sinova, and T. Jungwirth, Beyond
conventional ferromagnetism and antiferromagnetism: A phase with nonrelativistic
spin and crystal rotation symmetry, Phys. Rev. X \textbf{12}, 031042
(2022). 

\bibitem{Smejkal2022b} L. Šmejkal, J. Sinova, and T. Jungwirth, Emerging
research landscape of altermagnetism, Phys. Rev. X \textbf{12}, 040501
(2022). 

\bibitem{Jungwirth2025} T. Jungwirth, R. M. Fernandes, E. Fradkin,
A. H. MacDonald, J. Sinova, and L. Šmejkal, Altermagnetism: an unconventional
spin-ordered phase of matter, Newton \textbf{1}, 100162 (2025). 

\bibitem{Krempasky2024} J. Krempaský \textit{et al.}, Altermagnetic
lifting of Kramers spin degeneracy, Nature (London) \textbf{626},
517 (2024). 

\bibitem{Amin2024} O. J. Amin \textit{et al.}, Nanoscale imaging
and control of altermagnetism in MnTe, Nature (London) \textbf{636},
348 (2024). 

\bibitem{Hiraishi2024} M. Hiraishi, H. Okabe, A. Koda, R. Kadono,
T. Muroi, D. Hirai, and Z. Hiroi, Nonmagnetic ground state in RuO$_{2}$
revealed by muon spin rotation, Phys. Rev. Lett. \textbf{132}, 166702
(2024). 

\bibitem{Uchida2020} M. Uchida, T. Nomoto, M. Musashi, R. Arita,
and M. Kawasaki, Superconductivity in uniquely strained RuO$_{2}$
films, Phys. Rev. Lett. \textbf{125}, 147001 (2020). 

\bibitem{Mazin2025} I. I. Mazin, Notes on altermagnetism and superconductivity,
AAPPS Bull. \textbf{35}, 18 (2025). 

\bibitem{Fukaya2025} Y. Fukaya, B. Lu, K. Yada, Y. Tanaka, and J.
Cayao, Superconducting phenomena in systems with unconventional magnets,
J. Phys.: Condens. Matter \textbf{37}, 313003 (2025). 

\bibitem{LiuHuLiu2026RPP} Z. Liu, H. Hu, and X.-J. Liu, Altermagnetism
and superconductivity: A short historical review, Rep. Prog. Phys.
\textbf{89}, 094501 (2026). 

\bibitem{Ouassou2023} J. A. Ouassou, A. Brataas, and J. Linder, dc
Josephson effect in altermagnets, Phys. Rev. Lett. \textbf{131}, 076003
(2023). 

\bibitem{Zhang2024} S.-B. Zhang, L.-H. Hu, and T. Neupert, Finite-momentum
Cooper pairing in proximitized altermagnets, Nat. Commun. \textbf{15},
1801 (2024). 

\bibitem{Chakraborty2024} D. Chakraborty and A. M. Black-Schaffer,
Zero-field finite-momentum and field-induced superconductivity in
altermagnets, Phys. Rev. B \textbf{110}, L060508 (2024). 

\bibitem{Sumita2025} S. Sumita, M. Naka, and H. Seo, Phase-modulated
superconductivity via altermagnetism, Phys. Rev. B \textbf{112}, 144510
(2025). 

\bibitem{Sim2025} G. Sim and J. Knolle, Pair density waves and supercurrent
diode effect in altermagnets, Phys. Rev. B \textbf{112}, L020502 (2025).

\bibitem{Hong2025} S. Hong, M. J. Park, and K.-M. Kim, Unconventional
$p$-wave and finite-momentum superconductivity induced by altermagnetism
through the formation of Bogoliubov Fermi surface, Phys. Rev. B \textbf{111},
054501 (2025).

\bibitem{HuLiuLiu2025} H. Hu, Z. Liu, and X.-J. Liu, Unconventional
superconductivity of an altermagnetic metal: Polarized BCS and inhomogeneous
FFLO states, Phys. Rev. B \textbf{112}, 184501 (2025).

\bibitem{LiuHuLiu2026PRB} Z. Liu, H. Hu, and X.-J. Liu, Fulde-Ferrell-Larkin-Ovchinnikov
states and topological Bogoliubov Fermi surfaces in altermagnets:
An analytical study, Phys. Rev. B \textbf{113}, 024518 (2026). 

\bibitem{LiuHu2026AAPPS} X.-J. Liu and H. Hu, Altermagnetism-driven
FFLO superconductivity in finite-filling 2D lattices, AAPPS Bull.
\textbf{36}, 6 (2026).

\bibitem{Tolbatov2026} I. Tolbatov and L. Salasnich, Altermagnetism
across the BCS-BEC crossover, arXiv:2609.14613. 

\bibitem{Zhao2026} H. Zhao, P. Zou, X.-J. Liu, and H. Hu, Highly
anisotropic collective modes of altermagnetic superconductors with
Bogoliubov Fermi surfaces, arXiv:2610.01011.

\bibitem{Zhu2023} D. Zhu, Z.-Y. Zhuang, Z. Wu, and Z. Yan, Topological
superconductivity in two-dimensional altermagnetic metals, Phys. Rev.
B \textbf{108}, 184505 (2023). 

\bibitem{Brekke2023} B. Brekke, A. Brataas, and A. Sudbø, Two-dimensional
altermagnets: superconductivity in a minimal microscopic model, Phys.
Rev. B \textbf{108}, 224421 (2023). 

\bibitem{FF1964} P. Fulde and R. A. Ferrell, Superconductivity in
a strong spin-exchange field, Phys. Rev. \textbf{135}, A550 (1964). 

\bibitem{LO1965} A. I. Larkin and Yu. N. Ovchinnikov, Nonuniform
state of superconductors, Zh. Eksp. Teor. Fiz. \textbf{47}, 1136 (1964)
{[}Sov. Phys. JETP \textbf{20}, 762 (1965){]}. 

\bibitem{Casalbuoni2004} R. Casalbuoni and G. Nardulli, Inhomogeneous
superconductivity in condensed matter and QCD, Rev. Mod. Phys. \textbf{76},
263 (2004). 

\bibitem{Das2024} P. Das, V. Leeb, J. Knolle, and M. Knap, Realizing
altermagnetism in Fermi-Hubbard models with ultracold atoms, Phys.
Rev. Lett. \textbf{132}, 263402 (2024). 

\bibitem{Makhalov2014} V. Makhalov, K. Martiyanov, and A. Turlapov,
Ground-state pressure of quasi-2D Fermi and Bose gases, Phys. Rev.
Lett. \textbf{112}, 045301 (2014). 

\bibitem{Ries2015} M. G. Ries, A. N. Wenz, G. Zürn, L. Bayha, I.
Boettcher, D. Kedar, P. A. Murthy, M. Neidig, T. Lompe, and S. Jochim,
Observation of pair condensation in the quasi-2D BEC-BCS crossover,
Phys. Rev. Lett. \textbf{114}, 230401 (2015). 

\bibitem{Murthy2015} P. A. Murthy, I. Boettcher, L. Bayha, M. Holzmann,
D. Kedar, M. Neidig, M. G. Ries, A. N. Wenz, G. Zürn, and S. Jochim,
Observation of the Berezinskii-Kosterlitz-Thouless phase transition
in an ultracold Fermi gas, Phys. Rev. Lett. \textbf{115}, 010401 (2015). 

\bibitem{Fenech2016} K. Fenech, P. Dyke, T. Peppler, M. G. Lingham,
S. Hoinka, H. Hu, and C. J. Vale, Thermodynamics of an attractive
2D Fermi gas, Phys. Rev. Lett. \textbf{116}, 045302 (2016). 

\bibitem{Boettcher2016} I. Boettcher, L. Bayha, D. Kedar, P. A. Murthy,
M. Neidig, M. G. Ries, A. N. Wenz, G. Zürn, S. Jochim, and T. Enss,
Equation of state of ultracold fermions in the 2D BEC-BCS crossover
region, Phys. Rev. Lett. \textbf{116}, 045303 (2016). 

\bibitem{Randeria1989} M. Randeria, J.-M. Duan, and L.-Y. Shieh,
Bound states, Cooper pairing, and Bose condensation in two dimensions,
Phys. Rev. Lett. \textbf{62}, 981 (1989). 

\bibitem{He2015} L. He, H. Lü, G. Cao, H. Hu, and X.-J. Liu, Quantum
fluctuations in the BCS-BEC crossover of two-dimensional Fermi gases,
Phys. Rev. A \textbf{92}, 023620 (2015). 

\bibitem{Hu2006} H. Hu, X.-J. Liu, and P. D. Drummond, Equation of
state of a superfluid Fermi gas in the BCS-BEC crossover, Europhys.
Lett. \textbf{74}, 574 (2006). 

\bibitem{Diener2008} R. B. Diener, R. Sensarma, and M. Randeria,
Quantum fluctuations in the superfluid state of the BCS-BEC crossover,
Phys. Rev. A \textbf{77}, 023626 (2008). 

\bibitem{Bertaina2011} G. Bertaina and S. Giorgini, BCS-BEC crossover
in a two-dimensional Fermi gas, Phys. Rev. Lett. \textbf{106}, 110403
(2011). 

\bibitem{Shi2015} H. Shi, S. Chiesa, and S. Zhang, Ground-state properties
of strongly interacting Fermi gases in two dimensions, Phys. Rev.
A \textbf{92}, 033603 (2015). 

\bibitem{Salasnich2015} L. Salasnich and F. Toigo, Composite bosons
in the two-dimensional BCS-BEC crossover from Gaussian fluctuations,
Phys. Rev. A \textbf{91}, 011604(R) (2015).

\bibitem{Petrov2001} D. S. Petrov and G. V. Shlyapnikov, Interatomic
collisions in a tightly confined Bose gas, Phys. Rev. A \textbf{64},
012706 (2001). 

\bibitem{SM}See Supplemental Material at ... for additional details
on the mean-field phase diagram, GPF formalism, numerical calculations,
and the equation of state at the BEC-BCS crossover.

\bibitem{NSR1985} P. Nozières and S. Schmitt-Rink, Bose condensation
in an attractive fermion gas: From weak to strong coupling superconductivity,
J. Low Temp. Phys. \textbf{59}, 195 (1985).

\bibitem{Liu2006}X.-J. Liu and H. Hu, BCS-BEC crossover in an asymmetric
two-component Fermi gas, Europhys. Lett. \textbf{75}, 364 (2006).

\bibitem{Miller2007} D. E. Miller, J. K. Chin, C. A. Stan, Y. Liu,
W. Setiawan, C. Sanner, and W. Ketterle, Critical velocity for superfluid
flow across the BEC-BCS crossover, Phys. Rev. Lett. \textbf{99}, 070402
(2007). 

\bibitem{Weimer2015} W. Weimer, K. Morgener, V. P. Singh, J. Siegl,
K. Hueck, N. Luick, L. Mathey, and H. Moritz, Critical velocity in
the BEC-BCS crossover, Phys. Rev. Lett. \textbf{114}, 095301 (2015). 
\end{thebibliography}
\end{document}